\documentclass{appolb}
\usepackage{graphicx}
\usepackage{wrapfig}
\usepackage{amsmath,amsfonts,amssymb}
\usepackage{cite}
\usepackage{float}
\usepackage{color}
\usepackage[normalem]{ulem}
\usepackage{ulem}

\newcommand{\Ob}{\mathcal{O}}
\newcommand{\barechiralcondinlattice}{\left \langle \Bar{\psi}\,\psi \right \rangle}
\newcommand{\barechiralcond}{M_\ell}
\newcommand{\barechiralsusc}{\chi_\ell}

\newcommand{\imprsclfunc}{f_{G\chi}}
\newcommand{\rescM}{\tilde{M}}

\renewcommand\sout{\bgroup\color{blue} \ULdepth=-.5ex \ULset}

\begin{document}

\title{Leading-order finite-volume effects in the QCD chiral limit%
\thanks{Presented at Quark Confinement and Hadron Spectrum 2026, Wroc\text{\l}aw, Poland}
}
\author{Sabarnya Mitra
\thanks{Speaker, Email : smitra@physik.uni-bielefeld.de, smitra@ccnu.edu.cn}
\address{Fakult\"at f\"ur Physik, Universit\"at Bielefeld, D-33615 Bielefeld,
Germany}
\address{Key Laboratory of Quark and Lepton Physics, Institute of Particle Physics, Central China Normal University, Wuhan - 430079, Hubei, China}
}
\maketitle

\begin{abstract}

We present in this proceeding a systematic finite-volume analysis of improved chiral order parameter on $N_\tau=8$ lattices in (2+1)-flavor QCD for smaller-than-physical and physical light quark masses, using highly improved staggered fermions.
We show results of this chiral observable on various lattices of differing spatial extents, and compare them with $3$-d $O(2)$ finite volume scaling functions. We observe consistent agreement in the infinite-volume and chiral limits, between the leading-order finite-size scaling (LOFSS) corrections to these lattice results and the same obtained from Monte-Carlo studies involving FSS functions of $3$-d $O(2)$ spin models.

\end{abstract}
  
\section{Introduction}
\label{intro}
Given the instrumental role of Quantum Chromodynamics (QCD) chiral phase transition in constraining the universal behaviour and bounding the second order $Z(2)$ QCD critical point in the phase diagram, a careful ordering of the infinite-volume and chiral limits of related lattice data of chiral observables is essential. While the latter limit systematically reduces sub-leading regular and correction-to-scaling contributions to the critical singular behaviour, the former one controls the FSS terms in the scaling function of the non-analytic singular part of the relevant order parameter. In principle, both these limits are needed to enable a first direct lattice determination of the critical exponents \cite{Mitra:2024mke,Mitra:2025aeu}, highlighting the universality class of this phase transition. We focus in this work on the influence of finite-volume effects on chiral condensate in the proximity of the infinite-volume limit. It previously has been shown that, FSS corrections in 3-d $O(N)$ scaling functions can be described quite well using Taylor expansion in terms of a FSS scaling parameter $z_L\sim 1/L$ in a region where $z_L\ge 0.4$ \cite{Karsch:2023pga}. However, the functional dependence on $z_L$ in the limit $z_L\rightarrow 0$ has not been explored. We recently showed the $O(2)$ LOFSS correction to infinite-volume scaling function is not proportional to an integer power of $z_L$ but rather is proportional to $z_L^c$, with $c$ being a universal number expressed in terms of critical exponents of a given universality class \cite{Goswami:2026emu}. Here we show that this prediction agrees well with the LOFSS of our $(3+1)$-dimensional lattice results of chiral order parameter as function of temperature $T$, light-to-strange quark mass ratios $H$ and system size $L$ towards the chiral limit. 

\section{LOFSS corrections to scaling functions and results} 
\label{sec:Vol dep of ord param}

The key observable here is the \textit{improved} order parameter, $M(T,H,L)$, 
 \begin{equation}
     M(T,H,L) = \barechiralcond \,(T,H,L) - H\,\barechiralsusc\,(T,H,L)\; .
     \label{eq:M}
 \end{equation}
 Here, $\barechiralcond$ and $\barechiralsusc$ denote the renormalised versions of two-flavor light quark chiral condensate, $\barechiralcond=m_s\,\barechiralcondinlattice/f_K^{4}$,
and the total chiral susceptibility $\barechiralsusc=m_s\,\partial M_\ell/\partial m_\ell$, with kaon decay constant $f_K$ and 
unrenormalised chiral order parameter $\barechiralcondinlattice$.
The quantity $M$, defined in Eqn.\eqref{eq:M}, is free of additive 
and multiplicative
ultraviolet divergences. It is well-defined in the continuum limit with leading order regular term $\Ob(H^3)$ instead of $\Ob(H)$ and thus is a suitable observable sensitive to critical behaviour in the chiral limit. 
Close to the chiral critical point, one finds
\begin{equation}
    M = h_0^{-1/\delta} \,H^{1/\delta}\, \imprsclfunc(z,z_L)
    + M_{sub} \;,
    \label{eq:M-scaling}
\end{equation}
with non-universal parameter $h_0$ along with $M_{sub}$ referring to sub-dominant contributions arising from corrections-to-scaling as well as regular terms. The difference between scaling functions of $M_\ell$ and $\chi_\ell$, that is $f_G(z,z_L)$ and $f_\chi(z,z_L)$, gives the scaling function $\imprsclfunc(z,z_L)$ of Eqn.\eqref{eq:M-scaling}. It is controlled by its two arguments, scaling variable 
$z=z_0 \,(T-T_c)/(T_c\,H^{1/\beta\delta})$ 
and finite-size scaling variable
$z_L=z_{L,0}/(H^{\,\nu_c}L)$
where $T_c$ is the chiral phase transition temperature, $z_0$ and
$z_{L,0}$ are \textit{non-universal} parameters, and
$\nu_c=(1+1/\delta)/3$ involving critical exponent $\delta$ of the relevant $3$-d $O(2)$ universality class. It is therefore apparent that $z_L$
vanishes in infinite-volume ($1/L = 0$). 
\begin{figure}[htb]
\centerline{
\includegraphics[width=4.5cm]{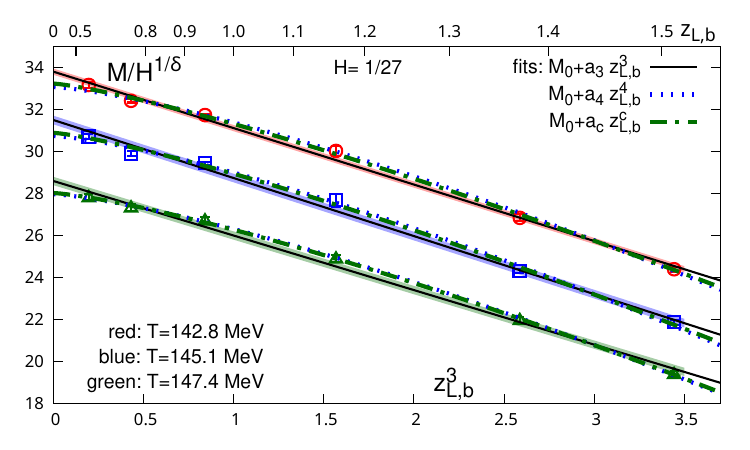}
\includegraphics[width=4.5cm]{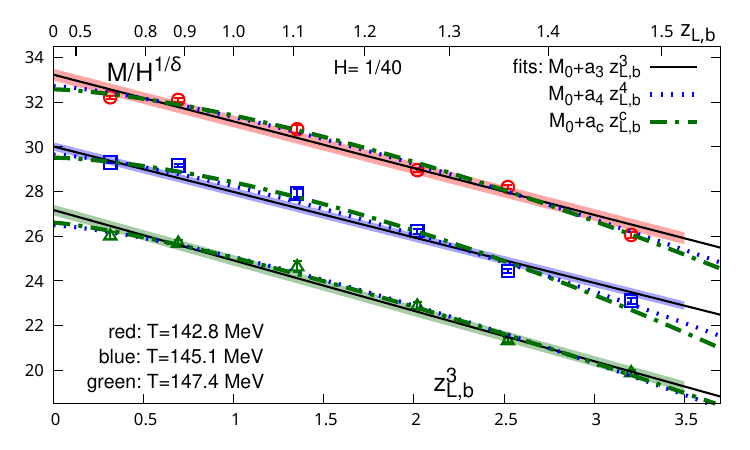}
\includegraphics[width=4.5cm]{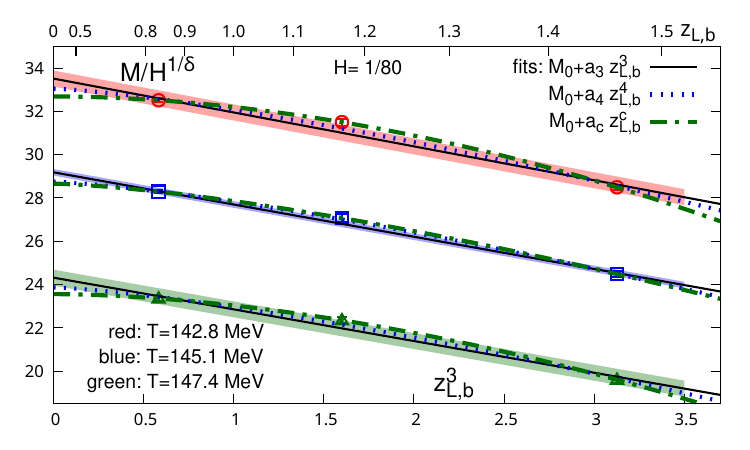}
}
\caption{Re-scaled order parameter $M/H^{1/\delta}$ as function of $z_{L,b}^3$ for three values of $T$ and $H=1/27 \,({\rm left}), 1/40 \,({\rm center}), 1/80 \,({\rm right})$, fitted with three fitting \textit{ans\"atze}.}
\label{Fig:rescM-data-pts}
\end{figure}
Using tree-level Symanzik-improved gauge and highly improved staggered quark (HISQ) actions, our working setup here utilises substantially extended existing data sets for $1/80 \leq H \leq 1/27$ for $T \in$ [143\,:\,147] MeV close to $T_c=145.1$ MeV, computed on $N_\sigma^3 \times \,8$ lattices with $24 \leq N_\sigma \leq 56$. 
\begin{table}[htb]
\begin{center}
\begin{tabular}{|c|c|c|c|c|c|}
\hline
	$H$ & $M_0(T)$ & $a_c$ & c &$s_1$&$s_2$ \\
\hline
	1/27 & 15.46(7)& -\,0.95(8) & 3.77(18)& 1.21(6) & -\,1.32(7) \\
	1/40 & 13.66(5)& -\,0.56(8) & 4.39(37)& 1.42(6) & -\,1.50(8) \\
	1/80 & 11.40(4)& -\,0.23(4) & 5.16(43)& 1.68(3) & -\,1.96(3)\\
\hline
\end{tabular}
\end{center}
	\caption{Results for joint fits of the lattice data points of $\tilde{M}=M/H^{1/\delta}$ in Fig.\ref{Fig:rescM-data-pts} with ansatz $\rescM(T) = M_0(T) \,+\, a_c\, z_{L,b}^c$. Here, $s_i = M_0(T) - M_0(T_i),\;{\rm for}\; i=1,2$, and 
	$T_1=142.8$ MeV, $T=145.1$ MeV and $T_2=147.4$~MeV, respectively.
}
\label{tab:fit}
\end{table}
Results for $M/H^{1/\delta}$ obtained
on these data sets are shown in Fig.\ref{Fig:rescM-data-pts}.
The initial plan was to analyse these data using a Taylor expansion
\cite{Mitra:2024mke,Mitra:2026bbg}
of $\imprsclfunc$ in $z_L$ around $z_L=0$.
However, a recent study \cite{Goswami:2026emu} performing detailed Monte-Carlo simulations of $O(2)$ spin models on cubic lattices has demonstrated that instead of the initially chosen expansion parameter $z_L$, the LOFSS correction goes like $\tilde{z}_L^2$ with expansion parameter $\tilde{z}_L$ where $\tilde{z}_L=z_L^{1/\nu_c} \approx z_L^{2.48}$ 
for $3$-d $O(2)$ universality class.
We therefore highlight in Fig.\ref{Fig:rescM-data-pts},
the results of different joint fits to the lattice data points of the rescaled order parameter $M/H^{1/\delta}$ at three values of $T$, 
using three choices of finite-volume ans\"atze having generic 
form\footnote{
The leading $T$-dependence of $a_c$ will arise at ${\cal O}(z \tilde{z}_L^2)$.},
$M=M_0 + a_c\,z_{L,b}^c$, 
with $z_{L,b}=H^{-\nu_c}/L$.
While the first two are obtained by fixing $c=3,4$ and keeping $a_c$ free, the third one comprises both $c$ and $a_c$ as free fitting parameters. We tabulate these values at $T=T_c$ in Tab.\ref{tab:fit}, where we observe with smaller values of light quark masses, the leading-order FSS correction term indeed approaches a behaviour resembling $z_L^{2/\nu_c} \approx z_L^{4.96}$ as predicted from Monte-Carlo $3$-d $O(2)$ spin model analysis \cite{Goswami:2026emu}. Besides this we note towards the chiral limit ($H \to 0$), the FSS effects at $T=T_c$ become less dominant and better controlled, reflected by the reducing value of $H$-\,dependent coefficient $a_c$.

\section{Summary and Outlook}
\label{sec: Summ and outlook}

We have demonstrated that the finite-size scaling (FSS) corrections of continuum-improved chiral condensate in the presence of staggered fermions to the leading order close to infinite-volume limit ($1/L \to 0$), exhibit increasingly better consistency with $O(2)$ spin model predictions \cite{Goswami:2026emu} as one approaches towards the chiral limit. This is a step towards the first study benchmarking lattice QCD results with 
LOFSS corrections of $3$-d $O(2)$ spin model finite-volume scaling functions in the small $z_L$ regime. This significantly eliminates ansatz-dependent systematic uncertainties in infinite-volume extrapolated estimates of the order parameter, and thus consequently in the parameter-independent extraction of $3$-d $O(2)$ critical exponents from direct lattice QCD simulations \cite{Mitra:2024mke}. Apparently this improving agreement towards the chiral limit is attributed to the diminishing magnitude of $H$-dependent analytic regular terms in the sub-leading sector, which effectively enhances the influence of the universal non-analytic singular term of the $3$-d $O(2)$ scaling function close to vanishing $z_L$ in the observable results. 
As an outlook, this potentially paves a way to systematically disentangle finite-volume and regular contributions.

\section{Acknowledgements}

I sincerely acknowledge Frithjof Karsch for useful discussions. 
This work is supported by Deutsche Forschungsgemeinschaft, German Research Foundation Proj. No. 315477589-TRR 211. Relevant data analysis have been performed on the Bielefeld GPU cluster,
Paderborn clusters Noctua2 and Otus at the NHR Center for
Parallel Computing.
This work is partly supported by the National
Natural Science Foundation of China under Grant Nos.
12325508, 12293064, and 12293060 and the National Key Research and Development Program of China
under Contract No. 2022YFA1604900. 

\bibliographystyle{unsrt}
\bibliography{ref}

\end{document}